%% file: main.tex
\documentclass[aps,reprint,superscriptaddress,floatfix]{revtex4-2}

\input{config/preamble}

\begin{document}
\raggedbottom

\title{PhononAgent: Efficient and Autonomous Phonon Calculations via Fine-Tuning of Machine-Learned Force Fields}
\newcommand{\ustcHefei}{School of Artificial Intelligence and Data Science, University of Science and Technology of China, Hefei 230026, China}
\newcommand{\ustcSuzhou}{Suzhou Institute for Advanced Research, University of Science and Technology of China, Suzhou 215123, China}
\newcommand{\suzhouLab}{Suzhou National Laboratory, Suzhou 215123, China}

\author{Shuang Hu}
\affiliation{\ustcHefei}
\affiliation{\ustcSuzhou}
\affiliation{\suzhouLab}

\author{Ruoyu Wang}
\affiliation{\suzhouLab}

\author{Yuxiang Gao}
\affiliation{\ustcHefei}
\affiliation{\ustcSuzhou}

\author{Hongyu Wu}
\affiliation{\suzhouLab}

\author{Fengyu Xie}
\email{fengyu_xie@ustc.edu.cn}
\affiliation{\ustcHefei}
\affiliation{\ustcSuzhou}

\author{Zhicheng Zhong}
\affiliation{\ustcHefei}
\affiliation{\ustcSuzhou}
\affiliation{\suzhouLab}
\date[]{}

\begin{abstract}
\input{sections/00_abstract}
\end{abstract}

\maketitle

\section{Introduction}
\input{sections/01_introduction}

\section{Results}
\input{sections/03_results}

\section{Discussion}
\input{sections/04_discussion}

\section{Methods}
\input{sections/02_methods}

\section*{Code and Data Availability}
\input{sections/05_data_availability}

\begin{acknowledgments}
\input{sections/06_acknowledgments}

\end{acknowledgments}

\FloatBarrier

\bibliographystyle{apsrev4-2}
\bibliography{references}

\end{document}

%% file: config/preamble.tex
\usepackage{amsmath}
\usepackage{amssymb}
\usepackage{graphicx}
\usepackage{iftex}
\ifPDFTeX
  \usepackage[T1]{fontenc}
  \usepackage[utf8]{inputenc}
  \usepackage{lmodern}
  
\else
  \usepackage{fontspec}
  
\fi
\usepackage{dcolumn}
\usepackage{bm}
\usepackage{threeparttable}
\usepackage{xcolor}
\usepackage{placeins}
\usepackage[hidelinks]{hyperref}

\graphicspath{{figures/}}

%% file: sections/00_abstract.tex
Computational studies of phonon-related properties face two major challenges: the high computational cost of accounting for anharmonicity even in simple bulk crystals, and the expertise required to obtain physically relevant configurations and reference labels in structurally complex systems. Here, we introduce PhononAgent, a framework that combines few-shot fine-tuning of machine-learned force fields (MLFFs) with a large language model (LLM)-based agent. PhononAgent employs fine-tuned MLFFs for force constant evaluation while autonomously orchestrating and adapting phonon calculation workflows without substantial expert intervention. We first benchmark PhononAgent on bulk AgI for anharmonic properties, including lattice thermal conductivity, anharmonic phonon dispersions, and mode Grüneisen parameters. Few-shot fine-tuning reduces phonon-frequency errors to the order of $10^{-2}$~THz and thermal-conductivity errors to around 1\%, while achieving an approximately $10^{2}$-fold speedup over conventional density functional theory (DFT)-based workflows. The agent further diagnoses increased prediction errors under compression and adaptively revises its sampling strategy. To assess operational autonomy in structurally complex systems, we further investigate a silicon supercell containing vacancies and reconstructions and a MoSe$_2$/WS$_2$ heterobilayer. PhononAgent accurately reproduces the phonon spectra in both systems and autonomously addresses system-specific computational challenges, including construction of a dynamically stable Si supercell and resolution of unphysical interlayer separation during molecular dynamics (MD) sampling of MoSe$_2$/WS$_2$. These results demonstrate that combining few-shot MLFF fine-tuning with an LLM-based agent can alleviate both computational and operational barriers to phonon calculations, opening new opportunities for computational studies of phonon-related properties.

%% file: sections/01_introduction.tex
Phonons play a central role in thermal transport~\cite{cahillNanoscaleThermalTransport2014,fengQuantumMechanicalPrediction2016,snyderComplexThermoelectricMaterials2008}, structural stability~\cite{tadanoSelfconsistentPhononCalculations2015,fultzVibrationalThermodynamicsMaterials2010}, and phase transitions~\cite{biancoSecondorderStructuralPhase2017,hellmanTemperatureDependentEffective2013}.
Computational studies of these phenomena rely on an accurate description of the potential-energy surface (PES), whose second- and higher-order derivatives determine harmonic phonon properties and anharmonic phonon interactions, respectively~\cite{baroniPhononsRelatedCrystal2001,togoFirstprinciplesPhononCalculations2023}.
Evaluating force constants using density functional theory (DFT) can be computationally demanding, particularly when anharmonicity is important. Larger supercells, lower symmetry, higher-order force constants, and calculations at multiple volumes can all increase the computational cost~\cite{togoImplementationStrategiesPhonopy2023,togoFirstprinciplesPhononCalculations2023}.
Even in simple bulk crystals, the large number of atomic configurations required can make such calculations prohibitively expensive.

Beyond computational cost, phonon calculations often require substantial domain expertise. In structurally complex systems involving defects, surfaces, or interfaces, even identifying physically relevant configurations and generating appropriate reference data can be challenging. Although established software packages such as Phonopy~\cite{togoFirstPrinciplesPhonon2015}, Phono3py~\cite{togoDistributionsPhononLifetimes2015,togoFirstprinciplesPhononCalculations2023}, and ShengBTE~\cite{liShengBTESolverBoltzmann2014} offer a wide range of capabilities, researchers must still design system-specific computational workflows, prepare inputs, coordinate the calculations, and diagnose and resolve failures during execution~\cite{vrizaMultiagenticAIFramework2026}.
The expertise these tasks demand poses an additional barrier to computational studies of phonons.

Recent advances in machine-learned force fields (MLFFs) and large language model (LLM)-based agents offer promising solutions to these challenges. MLFFs can predict atomic forces at a fraction of the cost of DFT~\cite{deringerMachineLearningInteratomic2019}. When a target system is underrepresented in the pretraining data~\cite{hwangFinetuningBulkOriented2026}, fine-tuning on just a few DFT-labeled configurations can substantially reduce prediction errors~\cite{wangPretrainingFinetuningDistillation2025a,potaThermalConductivityPredictions2026}. Meanwhile, LLM-based agents have demonstrated the ability to interpret research goals, automate scientific workflows, invoke specialized tools, and adapt computational strategies based on execution feedback~\cite{koElAgentePotente2026,boikoAutonomousChemicalResearch2023,m.branAugmentingLargeLanguage2024,vrizaMultiagenticAIFramework2026}.

\input{figures/fig1/fig1_framework}

Here, we introduce PhononAgent, a framework for efficient and autonomous phonon calculations that combines few-shot fine-tuning of pretrained MLFFs with an LLM-based agent (Fig.~\ref{fig:phononagent_framework}).
For a given material, PhononAgent samples physically relevant atomic configurations using a pretrained MLFF and selects representative configurations for DFT labeling. The resulting energies, forces, and virials are used to fine-tune the MLFF, which is subsequently employed to evaluate the force constants required for phonon calculations.
Equipped with domain-specific skills that provide scientific and operational knowledge, the agent autonomously analyzes execution feedback, makes computational decisions, and adapts its strategies throughout.

To assess the computational efficiency of PhononAgent in calculating  phonon-related properties, we first investigate bulk AgI's lattice thermal conductivity, anharmonic phonon dispersions, and mode Grüneisen parameters. Using only a few DFT-labeled configurations for fine-tuning, PhononAgent reduces the mean absolute error (MAE) of phonon frequencies to the order of $10^{-2}$~THz and the mean absolute percentage error (MAPE) of lattice thermal conductivity by an order of magnitude, while achieving a 139-fold speedup in thermal-conductivity calculations compared with conventional DFT-based calculations. In addition, PhononAgent autonomously investigates the origin of increased phonon-frequency errors under compression and adjusts its sampling strategy to improve accuracy at all studied volumes. We further assess the operational autonomy of PhononAgent in two structurally complex systems: a silicon supercell containing vacancies and reconstructions and a MoSe$_2$/WS$_2$ heterobilayer. Beyond accurately reproducing phonon spectra in both systems, PhononAgent exhibits the capability to address system-specific computational challenges. At the researcher's request, the agent autonomously constructs and screens single-vacancy Si supercells to select a dynamically stable candidate for phonon calculations. During molecular dynamics (MD) sampling of the heterobilayer, the agent autonomously detects an unphysical increase in the interlayer spacing and modifies the simulation script to introduce a restoring force that maintains a physically reasonable separation.

Together, these results demonstrate that combining few-shot MLFF fine-tuning with an LLM-based agent can alleviate both computational and operational barriers to phonon calculations, facilitating computational studies of phonon-related properties in diverse materials systems.

%% file: figures/fig1/fig1_framework.tex
\begin{figure*}[t]
  \centering
  \includegraphics[width=\textwidth,trim={30bp 170bp 0bp 140bp},clip]{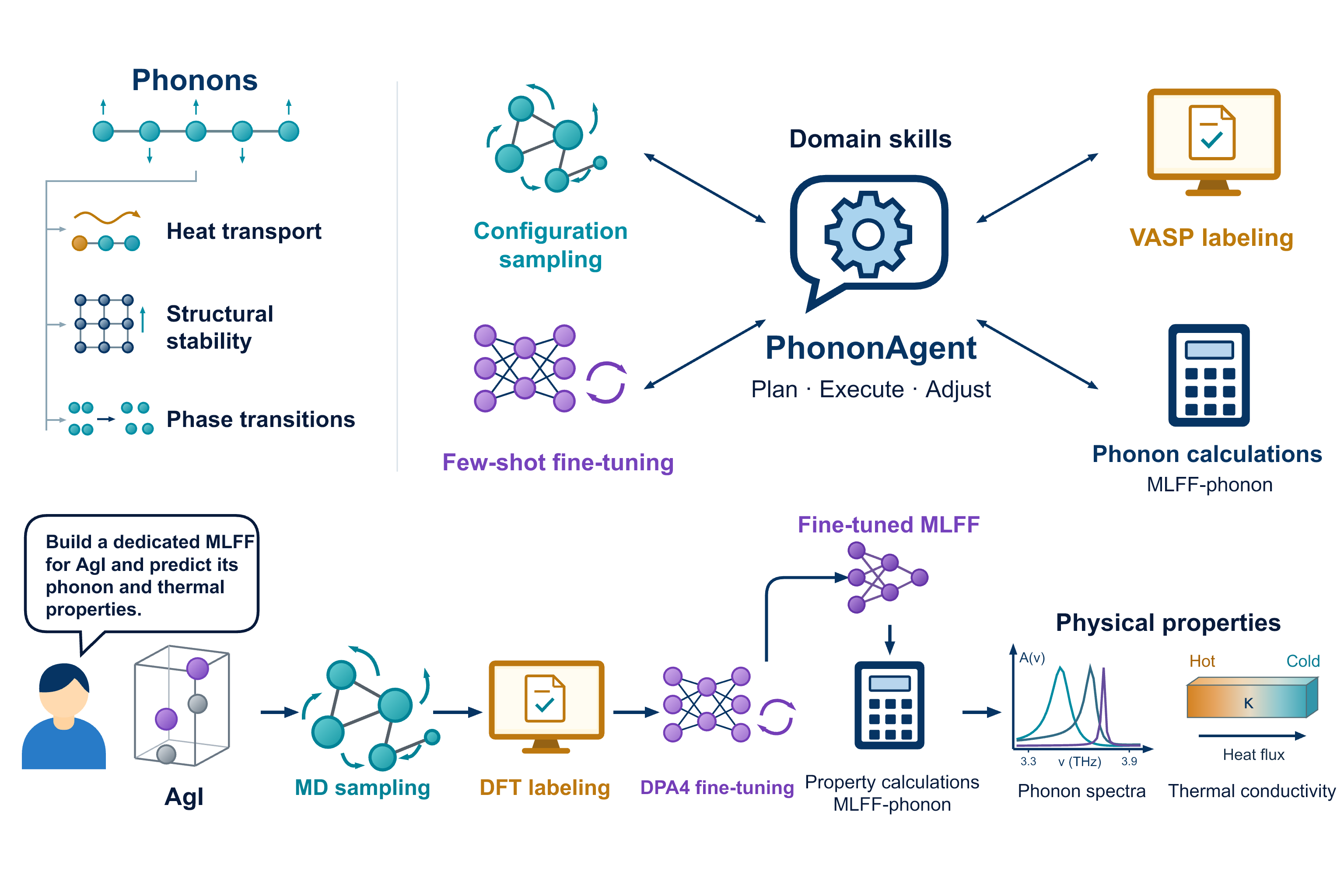}
  \caption{\textbf{PhononAgent framework combining fine-tuned MLFFs and LLM-based agents.}
  Top left: Phonons govern heat transport, structural stability, and phase transitions. Top right: Guided by domain-specific skills, PhononAgent autonomously plans, executes, and adjusts computational tasks. Bidirectional arrows represent tool invocations and execution feedback.
  Bottom: A phonon calculation for AgI begins with a natural-language request. PhononAgent coordinates MD sampling, DFT labeling, and DPA-4 fine-tuning to obtain an accurate MLFF. It then uses this model to calculate phonon spectra and lattice thermal conductivity.}
  \label{fig:phononagent_framework}
\end{figure*}

%% file: sections/03_results.tex
\input{figures/fig2_agi_harmonic/fig2_agi_harmonic}

\subsection{Efficient Anharmonic Phonon Calculations in AgI}
\label{sec:results_agi_finetuning}

To assess the accuracy and computational efficiency of few-shot fine-tuned MLFFs in phonon calculations involving anharmonic effects, we benchmark PhononAgent on bulk AgI. Using the thermal-snapshot method described in the Methods section, PhononAgent generates candidate configurations in a 72-atom supercell and selects nine representative configurations by maximizing information entropy using QUESTS~\cite{schwalbe-kodaModelfreeEstimationCompleteness2025}. These configurations are subsequently labeled with DFT and used to fine-tune a pretrained DPA-4~\cite{liDPA4PushingAccuracyCost2026} MLFF.

We first examine the accuracy of the fine-tuned MLFF in describing harmonic lattice dynamics. Fine-tuning reduces the mean absolute error (MAE) in phonon frequencies from 0.1502 to 0.00639~THz (Fig.~\ref{fig:agi_harmonic}(a)). Beyond phonon frequencies at a fixed volume, an accurate description of lattice dynamics also requires capturing their response to volume changes. To evaluate this capability, we calculate the mode Gr\"uneisen parameters ($\gamma$) of AgI, for which fine-tuning reduces the MAE from 1.4967 to 0.0442 (Fig.~\ref{fig:agi_harmonic}(b,c)). We further evaluate the transferability of the fine-tuned MLFF to scaled structures at $0.9V_0$ and $1.1V_0$ without including training configurations at either volume. Compared with the pretrained MLFF, the fine-tuned model reduces the MAE in phonon frequencies from 0.1582 to 0.07878~THz at the compressed volume and from 0.1371 to 0.02218~THz at the expanded volume (Fig.~\ref{fig:agi_harmonic}(d,e)). Few-shot fine-tuning thus improves predictions of both the phonon frequencies at equilibrium and their dependence on volume.

\input{figures/fig3_agi_anharmonic/fig3_agi_anharmonic}

We further investigate whether these improvements extend to properties governed by anharmonic phonon interactions. Specifically, we evaluate the real part of the phonon self-energy ($\Delta$) and the phonon half-linewidth ($\Gamma$), which characterize anharmonic frequency shifts and phonon damping, respectively. At 300~K, fine-tuning reduces the MAE of $\Delta$ from 0.12934 to 0.00282~THz and the mean absolute percentage error (MAPE) of $\Gamma$ from 643.8\% to 11.98\% (Fig.~\ref{fig:agi_anharmonic}(a--c)). These improvements are also reflected in the phonon spectra. At $\mathbf{q}=(0.462,0.077,0.429)$ in fractional reciprocal coordinates, fine-tuning substantially improves the predicted positions and widths of several spectral peaks, particularly in the low-frequency region (Fig.~\ref{fig:agi_anharmonic}(d)). The improved description of anharmonic phonon interactions translates into more accurate predictions of lattice thermal conductivity. To compare the MLFF predictions with the DFT results, we calculate the lattice thermal conductivity at fixed volumes, neglecting thermal expansion and temperature-induced phase transitions. Over the temperature range of 100--1000~K, fine-tuning reduces the MAPE in lattice thermal conductivity from 71.76\% to 5.61\% (Fig.~\ref{fig:agi_anharmonic}(e)). Together, these results demonstrate that fine-tuning with only nine DFT-labeled configurations substantially improves the description of both harmonic lattice dynamics and anharmonic phonon interactions.

\input{tables/table2/table2_agi_cost}

Having established the accuracy of the fine-tuned MLFF, we estimate the computational cost of lattice thermal conductivity calculations. In the conventional DFT-based workflow, evaluating forces for 1,260 finite-displacement configurations takes approximately 1,532~h and accounts for most of the computational cost. In contrast, our few-shot fine-tuning strategy only requires DFT for labeling nine configurations at a computational cost of approximately 11~h, and the additional costs for MLFF fine-tuning and subsequent MLFF-based finite-displacement calculations (Table~\ref{tab:agi_computational_cost}) are negligible. This corresponds to an estimated 139-fold reduction in the computational cost while maintaining comparable prediction accuracy. Therefore, few-shot fine-tuned MLFFs can substantially reduce the computational cost of anharmonic phonon calculations.

Despite the high accuracy achieved by thermal-snapshot fine-tuning near equilibrium, PhononAgent identifies relatively large phonon-frequency errors under compression (Fig.~\ref{fig:agi_harmonic}(a,d)) and attributes them to the lack of volume variation in the fixed-volume training configurations. It therefore switches to isothermal--isobaric (NPT) MD sampling and selects 25 configurations using QUESTS, including the initial frame. The resulting training set covers a broader range of volumes (Fig.~\ref{fig:agi_harmonic}(f)). Fine-tuning with these configurations improves phonon predictions away from the equilibrium volume ($V_0$), particularly under compression, yielding frequency MAEs of 0.03572, 0.01018, and 0.01925~THz at $0.9V_0$, $V_0$, and $1.1V_0$, respectively (Fig.~\ref{fig:agi_harmonic}(a,d,e)). The improved volume transferability, however, comes at the expense of slightly reduced accuracy near equilibrium. Over 100--1000~K, MD-based fine-tuning yields a lattice thermal conductivity MAPE of 15.22\%, compared with 71.76\% for the pretrained DPA-4 and 5.61\% for thermal-snapshot fine-tuning (Fig.~\ref{fig:agi_anharmonic}(e)). These results reveal a trade-off between near-equilibrium accuracy and transferability across volumes. Nevertheless, this example demonstrates the ability of PhononAgent to diagnose deficiencies in training data and adapt its sampling strategy accordingly.

\input{figures/fig4_si9/fig4_si9}

\subsection{Operational Autonomy in Structurally Complex Systems}
\label{sec:results_si9}

In structurally complex systems, constructing suitable crystal structures and generating physically relevant training configurations require substantial domain expertise. To assess how PhononAgent handles these challenges, we examine two systems: a reconstructed Si supercell with a vacancy along with a MoSe$_2$/WS$_2$ heterobilayer featuring weak interlayer interactions.

We first examine PhononAgent's ability to construct a dynamically stable Si structure. Starting from the two-atom primitive cell of diamond Si, PhononAgent generates candidate supercells containing 4, 6, 8, 10, and 12 atoms, introduces a single vacancy into each, and relaxes the resulting structures using pretrained DPA-4. To guarantee dynamical stability, PhononAgent checks the phonon spectra of the relaxed structures for imaginary modes and selects a nine-atom configuration derived from a ten-atom supercell. The parent ten-atom supercell is generated from the two-atom FCC primitive cell using the supercell matrix
\begin{equation}
M=
\begin{pmatrix}
-1 & -1 & 1\\
1 & 0 & 1\\
-2 & 1 & 1
\end{pmatrix}.
\end{equation}

The reconstructed Si network obtained from DFT relaxation exhibits distorted local bonding environments (Fig.~\ref{fig:si9_finetuning}(a,b)). Realizing the potential limitations of pretrained MLFFs in describing these environments, PhononAgent generates training configurations through thermal-snapshot sampling in a 72-atom supercell. Fine-tuning DPA-4 on only nine DFT-labeled configurations reduces the phonon-frequency MAE from 0.1721 to 0.0281~THz and the MAPE of phonon half-linewidths at 300~K from 21.53\% to 3.98\% (Fig.~\ref{fig:si9_finetuning}(c,d)). 
The MAPE in lattice thermal conductivity over 100--1000~K also decreases from 35.57\% to 0.30\% (Fig.~\ref{fig:si9_finetuning}(e)).
This example demonstrates PhononAgent's ability to translate a natural-language research objective into structural exploration, targeted MLFF fine-tuning, and phonon calculations without requiring the researcher to specify an initial structure.

Even with a specified crystal structure, generating suitable training configurations can be challenging when pretrained MLFFs fail to capture the interactions essential for structural stability. To examine PhononAgent's ability to address such limitations, we consider a MoSe$_2$/WS$_2$ heterobilayer, where weak interlayer van der Waals interactions govern the interlayer separation and influence low-frequency lattice dynamics~\cite{chakrabortyQuadrupleMoirePockets2026,georgarasAccurateTransferableVerifiable2026}. During MD sampling with pretrained DPA-4, PhononAgent detects an unphysical increase in the interlayer separation (Fig.~\ref{fig:heterobilayer_finetuning}(b,c)).
It responds by modifying the MD script to introduce a linear restoring force that constrains the interlayer separation while allowing intralayer vibrations and relative lateral motion of the layers (Fig.~\ref{fig:heterobilayer_finetuning}(a)).
PhononAgent then selects six 96-atom configurations from the constrained MD trajectory for DFT labeling and fine-tuning. When the MD simulation is repeated under identical initial conditions without the restoring force, the fine-tuned MLFF
maintains a physically reasonable interlayer separation throughout the 12~ps trajectory (Fig.~\ref{fig:heterobilayer_finetuning}(c)), indicating an improved description of interlayer interactions. The phonon-frequency MAE decreases from 0.0996 to 0.0439~THz across the full spectrum and from 0.0742 to 0.0387~THz
in the low-frequency region (0--3~THz), where interlayer vibrational modes are expected to contribute (Fig.~\ref{fig:heterobilayer_finetuning}(d)).
The improved phonon predictions are further reflected in the vibrational free energy, whose MAE relative to DFT decreases from 1.4838 to 0.0107~meV/atom over 0--1000~K (Fig.~\ref{fig:heterobilayer_finetuning}(e)).

Together, these examples demonstrate how PhononAgent addresses challenges in structural construction and configurational sampling that would otherwise require substantial manual intervention and domain expertise.

\input{figures/fig5/fig5}

%% file: figures/fig2_agi_harmonic/fig2_agi_harmonic.tex
\begin{figure*}[t]
  \centering
  \includegraphics[width=\textwidth]{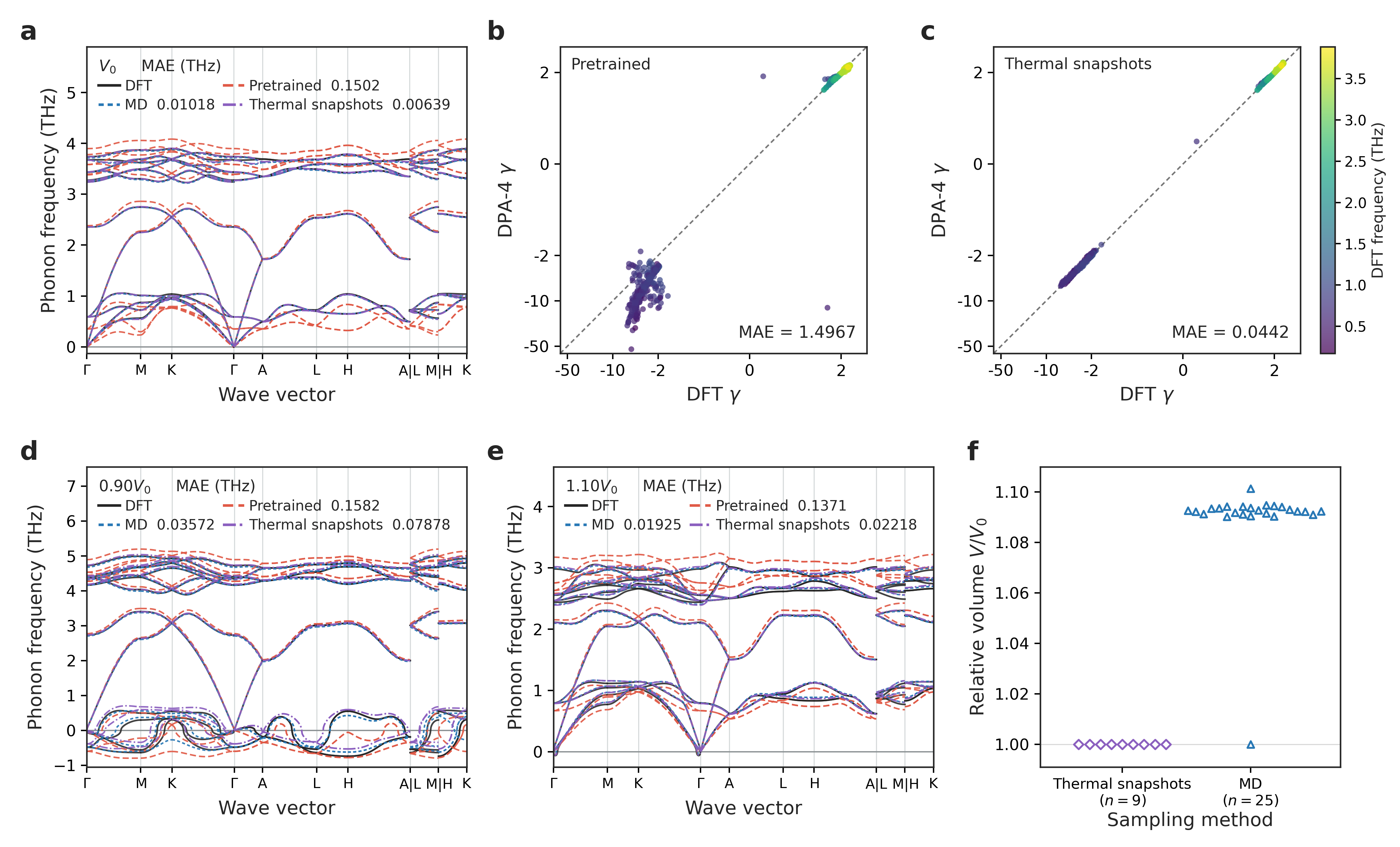}
    \caption{\textbf{Harmonic lattice dynamics of AgI at equilibrium ($V_0$) and scaled volumes.}
    (a,d,e) Phonon dispersions at $V_0$, $0.9V_0$, and $1.1V_0$, respectively, calculated using DFT, pretrained DPA-4, and DPA-4 fine-tuned with nine thermal-snapshot configurations (Thermal snapshots) or 25 MD-sampled configurations (MD).
    The MAEs are evaluated against DFT at the corresponding volumes.
    Negative frequencies represent imaginary phonon modes.
    Calculations at $V_0$ use a $5\times5\times3$ supercell with non-analytical correction (NAC), whereas those at $0.9V_0$ and $1.1V_0$ use $3\times3\times2$ supercells without NAC. All MAEs are reported in THz in the corresponding legends.
    (b,c) Comparison of mode Gr\"uneisen parameters ($\gamma$) from DFT with those predicted by (b) pretrained DPA-4 and (c) DPA-4 fine-tuned on thermal snapshots.
    Colors indicate DFT-calculated phonon frequencies, and dashed diagonal lines indicate perfect agreement with DFT.
    Both axes are linear for $|\gamma|\leq 1$ and logarithmic otherwise.
    (f) Relative volumes ($V/V_0$) of the training configurations obtained from the two sampling strategies.
    All nine thermal-snapshot configurations are generated at $V_0$, whereas the MD training set comprises the equilibrium structure and 24 configurations sampled from a 50~K trajectory with volumes near $1.1V_0$.}
    \label{fig:agi_harmonic}
\end{figure*}

%% file: figures/fig3_agi_anharmonic/fig3_agi_anharmonic.tex
\begin{figure*}[t]
  \centering
  \includegraphics[width=\textwidth]{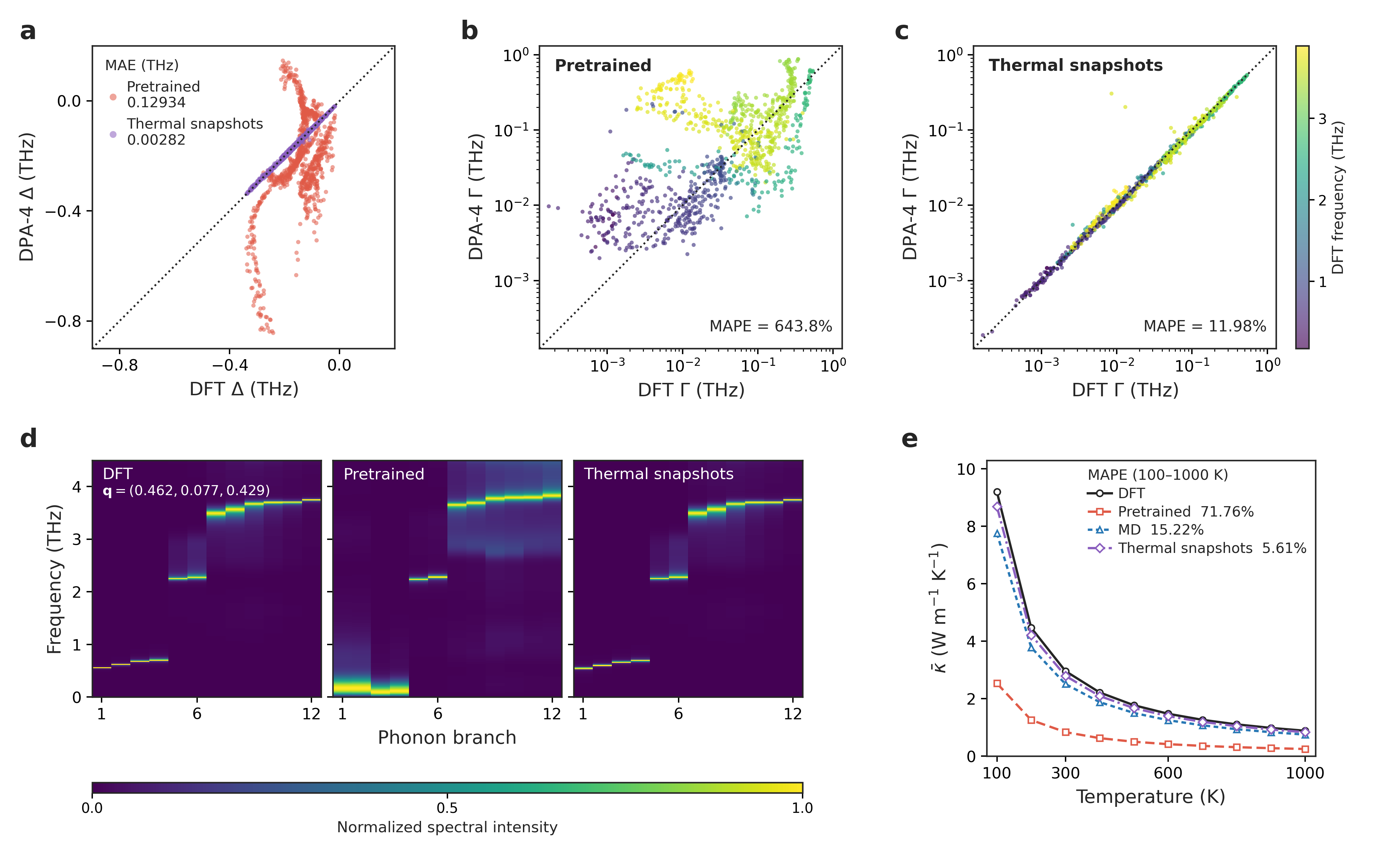}
    \caption{\textbf{Anharmonic lattice dynamics and lattice thermal conductivity of AgI.}
    All calculations are performed at the equilibrium volume $V_0$.
    (a) Real part of the phonon self-energy ($\Delta$) at 300~K,
    evaluated at the harmonic frequencies and compared with DFT
    for 921 phonon modes. All MAEs are reported in THz in the corresponding legends.
    (b,c) Phonon half-linewidths ($\Gamma$) at 300~K for 1,004 phonon modes. DFT results are compared with predictions from (b) pretrained DPA-4 and (c) DPA-4 fine-tuned on nine thermal-snapshot configurations.
    Colors indicate DFT-calculated phonon frequencies.
    Dotted diagonal lines in (a--c) indicate perfect agreement with DFT.
    (d) Branch-resolved phonon spectral functions at 300~K
    and $\mathbf{q}=(0.462,0.077,0.429)$ in fractional reciprocal coordinates, with each spectrum normalized to its peak intensity.
    (e) Direction-averaged lattice thermal conductivity ($\bar{\kappa}=\mathrm{Tr}(\boldsymbol{\kappa})/3$),
    calculated using DFT, pretrained DPA-4, and DPA-4 fine-tuned with
    nine thermal-snapshot configurations or 25 MD-sampled configurations. All MAPEs are reported as percentages in the corresponding legends.
    The MAE in (a) and the MAPE in (b,c) are evaluated over the respective
    sets of phonon modes, whereas the MAPE in (e) is evaluated over
    ten temperatures from 100 to 1000~K.}
    \label{fig:agi_anharmonic}
\end{figure*}

%% file: tables/table2/table2_agi_cost.tex
\begin{table*}[!htbp]
  \centering
  \begin{threeparttable}
    \caption{\textbf{Estimated computational cost of force constant evaluation for lattice thermal conductivity calculations in AgI.}
    All computational times are reported in hours.}
    \label{tab:agi_computational_cost}
    
    \begin{ruledtabular}
      \begin{tabular}{lcc}
        & DFT-based & MLFF-based \\
        \hline
        Number of DFT configurations & 1,260 & 9 \\
        DFT force evaluations (h)\tnote{a} & 1,532 & 11 \\
        MLFF fine-tuning (h)\tnote{b} & --- & 0.075 \\
        MLFF force evaluations (h)\tnote{c} & --- & Negligible \\
        Total estimated time (h) & 1,532 & 11 \\
        Estimated speedup & $1\times$ & $139\times$ \\
      \end{tabular}
    \end{ruledtabular}
    
    \begin{tablenotes}[flushleft]
      \footnotesize
      \item[a] Each DFT calculation is performed on 16 Intel Xeon CPU cores provided by Bohrium Cloud.
      The computational time is estimated by multiplying the number of configurations by the average wall-clock time of 50 completed DFT calculations.
      The DFT-based workflow requires six 300-atom configurations for fitting second-order force constants and 1,254 72-atom configurations for fitting third-order force constants.
      For simplicity, the same average computational time per configuration is assumed for both supercell sizes.
      The MLFF-based workflow requires DFT labeling of nine 72-atom thermal-snapshot configurations.
      Estimated DFT computational times are rounded to the nearest hour.
    
      \item[b] Fine-tuning DPA-4 for 270 steps takes 0.075~h on a single NVIDIA V100 GPU, including initialization and compilation.
    
      \item[c] The time required for MLFF force evaluations on an NVIDIA V100 GPU is negligible compared with that for DFT calculations.
      The reported totals exclude configuration sampling, selection, force constant construction, phonon transport calculations, and queueing.
    \end{tablenotes}
  \end{threeparttable}
\end{table*}

%% file: figures/fig4_si9/fig4_si9.tex
\begin{figure*}[t]
  \centering
  \includegraphics[width=\textwidth]{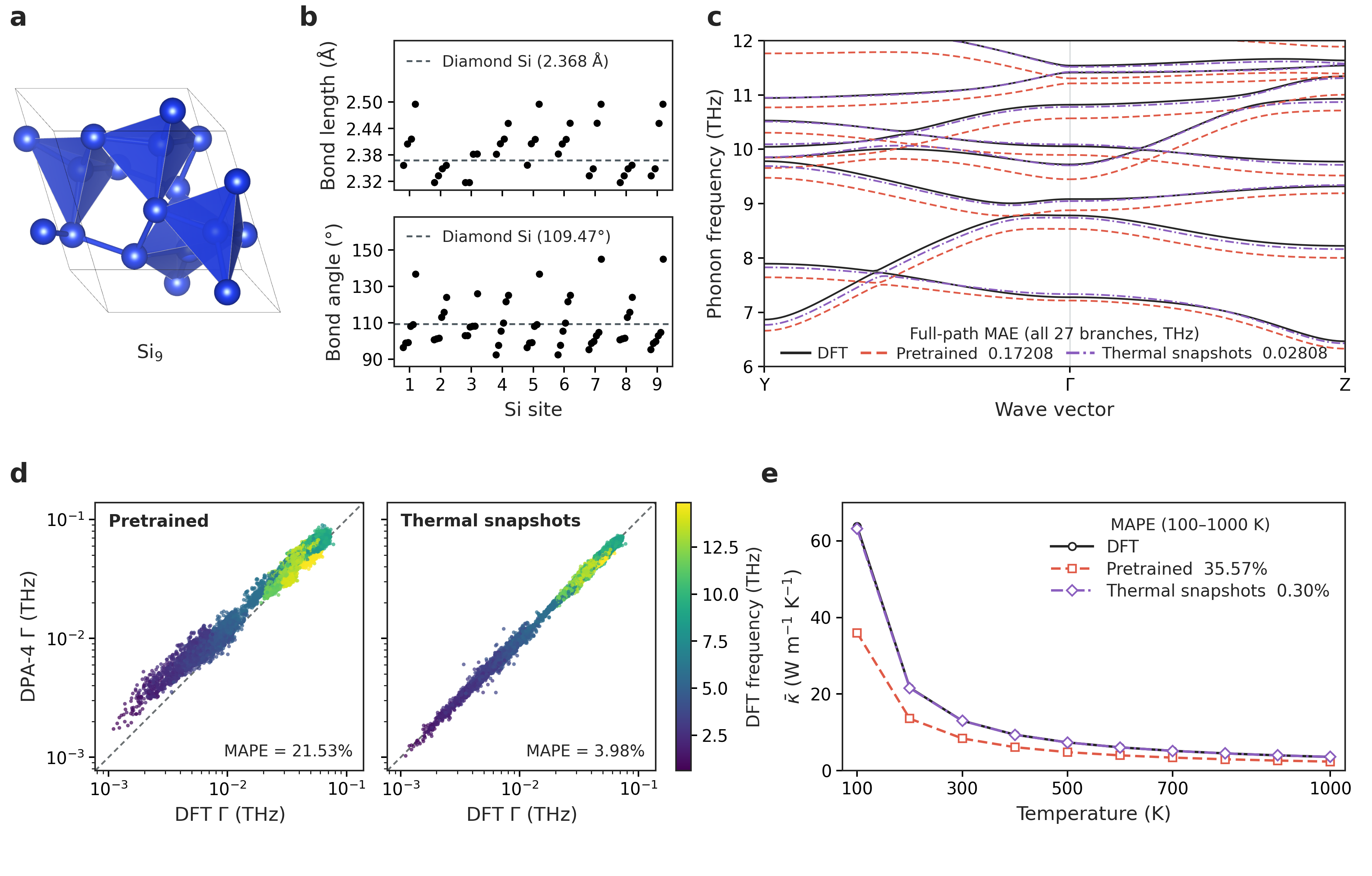}
    \caption{\textbf{Local bonding and lattice dynamics of reconstructed Si$_9$.}
    (a) Crystal structure of reconstructed Si$_9$ after removal of one atom from a ten-atom supercell of diamond Si and subsequent relaxation using DFT.
    (b) Si--Si bond lengths (top) and bond angles (bottom) at each Si site,
    evaluated using up to four nearest neighbors within a cutoff radius
    of 2.8~\AA{}. Dashed lines indicate the corresponding values in diamond Si.
    (c) Phonon dispersions along the $Y$--$\Gamma$--$Z$ path in the frequency
    range of 6--12~THz, calculated using DFT, pretrained DPA-4,
    and DPA-4 fine-tuned with nine thermal-snapshot configurations.
    The MAEs relative to DFT are evaluated over all 27 phonon branches
    along the full wave-vector path. All MAEs are reported in THz in the corresponding legends.
    (d) Comparison of phonon half-linewidths ($\Gamma$) at 300~K for 17,979 phonon modes. The left and right panels compare DFT results with predictions from pretrained and fine-tuned DPA-4, respectively.
    Colors indicate DFT-calculated phonon frequencies, and dashed
    diagonal lines indicate perfect agreement with DFT.
    (e) Direction-averaged lattice thermal conductivity,
    $\bar{\kappa}=\mathrm{Tr}(\boldsymbol{\kappa})/3$,
    calculated at the equilibrium volume using DFT and the two MLFFs. All MAPEs are reported as percentages in the corresponding legends.
    The MAPEs in (d) and (e) are evaluated relative to DFT over
    the 17,979 phonon modes and ten temperatures from 100 to 1000~K,
    respectively.}
  \label{fig:si9_finetuning}
\end{figure*}

%% file: figures/fig5/fig5.tex
\begin{figure*}[t]
  \centering
  \includegraphics[width=\textwidth]{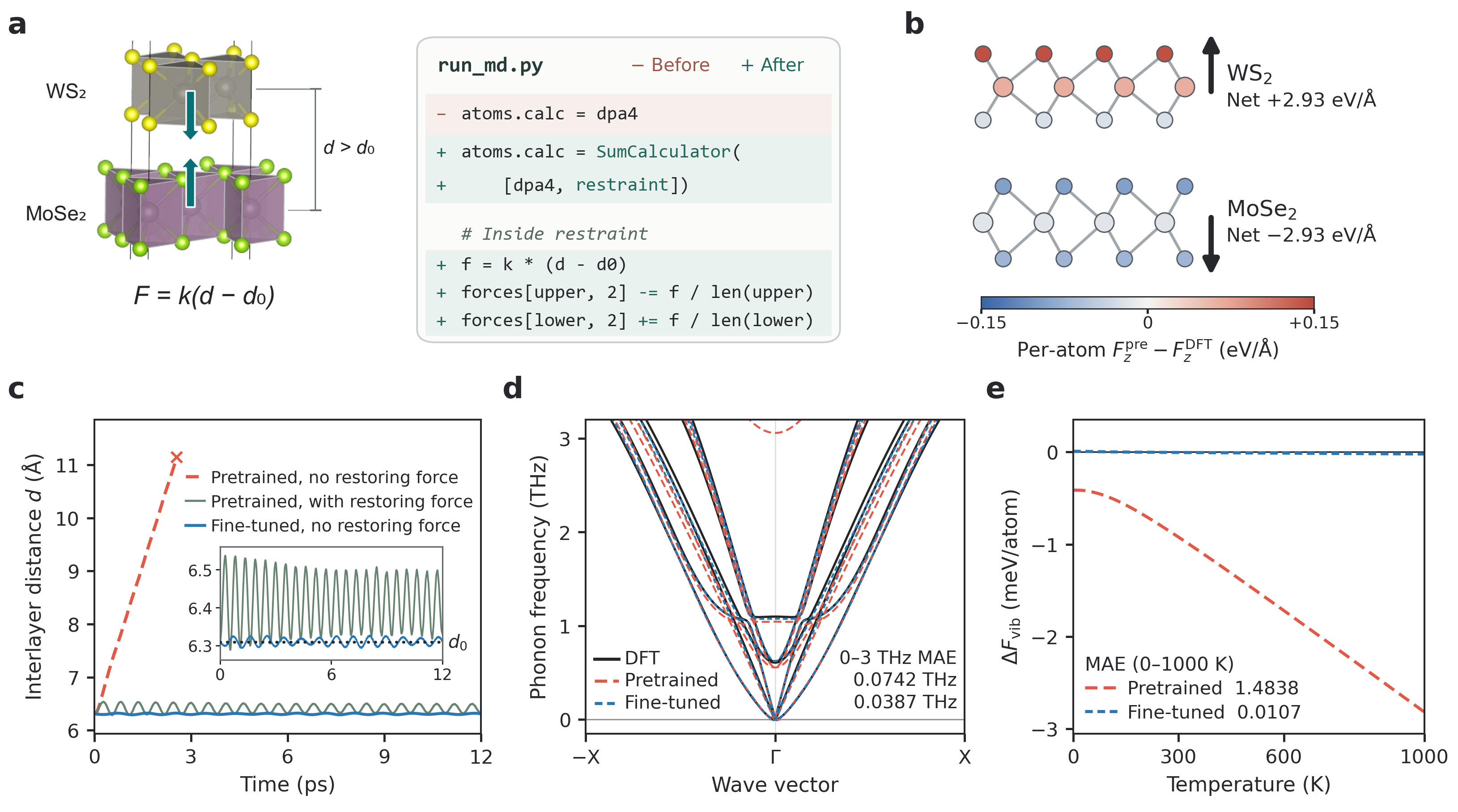}
    \caption{\textbf{Interlayer interactions and vibrational properties of a MoSe$_2$/WS$_2$ heterobilayer.}
    (a) Left: Schematic of the interlayer restoring force introduced by PhononAgent. The interlayer separation $d$ is defined as the difference between the mean $z$ coordinates of the two layers, with $d_0$ denoting its initial value. Arrows indicate the uniform restoring forces applied to each atom in both layers when $d>d_0$. Right: Illustration of the code modification applied by PhononAgent to introduce the restoring force.
    (b) Schematic of atomic force errors along the layer normal ($\Delta F_z=F_z^{\mathrm{pre}}-F_z^{\mathrm{DFT}}$) in the initial structure.
    Colors indicate individual atomic force errors, and black arrows indicate their sum over each layer.
    (c) Evolution of the interlayer separation during MD simulations at 50~K using pretrained DPA-4 with and without the restoring force, and fine-tuned DPA-4 without the restoring force. All simulations start from identical atomic positions and velocities. The cross marks the termination of the unrestrained simulation using pretrained DPA-4. The inset panel shows the remaining two trajectories on a finer vertical scale.
    The dotted horizontal line indicates $d_0$.
    (d) Low-frequency phonon dispersions along the
    $-X$--$\Gamma$--$X$ path, calculated using DFT, pretrained DPA-4,
    and fine-tuned DPA-4.
    The MAEs relative to DFT are evaluated over phonon modes with
    DFT-calculated frequencies between 0 and 3~THz.
    (e) Error in vibrational free energy per atom relative to DFT ($\Delta F_{\mathrm{vib}}=F_{\mathrm{vib}}^{\mathrm{MLFF}}-F_{\mathrm{vib}}^{\mathrm{DFT}}$) for pretrained and fine-tuned DPA-4. The MAEs are evaluated over 101 equally spaced temperatures from 0 to 1000~K. All MAEs are reported in meV/atom in the corresponding legends.}
    \label{fig:heterobilayer_finetuning}
\end{figure*}

%% file: sections/04_discussion.tex
In this study, we introduce PhononAgent to address two major
challenges in computational studies of phonons: the high cost
of first-principles calculations and the domain expertise
required to design and execute computational workflows.
By combining few-shot fine-tuning of pretrained MLFFs with
an LLM-based agent, PhononAgent enables efficient and
autonomous phonon calculations. In bulk AgI, fine-tuning
with only nine DFT-labeled configurations substantially
improves the description of harmonic lattice dynamics and
anharmonic phonon interactions, reducing the MAPE in lattice
thermal conductivity to 5.61\% while lowering the estimated
computational cost of force constant evaluation by two orders
of magnitude. The reconstructed Si supercell with a vacancy and the MoSe$_2$/WS$_2$ heterobilayer illustrate how PhononAgent handles structurally complex systems. Across these examples, PhononAgent constructs suitable crystal structures, generates physically relevant training configurations, and adjusts its computational strategy when problems arise.

While previous studies have demonstrated the effectiveness
of targeted MLFF fine-tuning for phonon calculations~\cite{potaThermalConductivityPredictions2026,kokerPFTPhononFinetuning2026,grandelTargetedFinetuningMachinelearning2026}
and the potential of LLM-based agents to automate atomistic
simulations~\cite{vrizaMultiagenticAIFramework2026,campbellMDCrowAutomatingMolecular2026},
our results highlight the benefits of integrating these two
approaches. The accuracy and transferability of a fine-tuned
MLFF depend not only on the amount of reference data but also
on how the training configurations are generated.
As demonstrated in AgI, different sampling strategies involve
a trade-off between near-equilibrium accuracy and
transferability across volumes. For vacancy-containing Si,
constructing a suitable initial structure requires considering dynamical stability. In the heterobilayer, 
the deficiencies of the pretrained MLFF can even prevent
the generation of physically meaningful training
configurations. Acquiring training data suited to a specific
research objective therefore requires domain-specific
judgment, particularly when an appropriate computational
strategy cannot be determined in advance. The ability of
PhononAgent to interpret computational feedback and revise
its strategy provides a means of addressing these
system-specific challenges.

Although the present case studies illustrate the potential
of PhononAgent, its reliability and generalizability remain
to be systematically evaluated. Benchmarks spanning a broader
range of materials and phonon-related tasks are needed to
assess not only the predictive accuracy of the resulting
MLFFs~\cite{anamComprehensiveAssessmentBenchmark2025},
but also the quality of the agent's scientific decisions,
its ability to recognize unexpected problems, and the
effectiveness of its responses~\cite{soleymanibrojeniGENIUS2026}.
Beyond phonon calculations, the integration of MLFF adaptation
with LLM-based agents could be extended to other atomistic
modeling tasks, including crystal structure prediction~\cite{huAcceleratingCrystalStructure2026} and general-purpose
MD simulations~\cite{campbellMDCrowAutomatingMolecular2026}. Our long-term goal is to lower computational costs and reduce the need for specialized expertise across a wide range of tasks in computational materials research.

%% file: sections/02_methods.tex
\subsection{Generation and Selection of Training Configurations}\label{sec:methods_training_configurations}

We generate candidate configurations using pretrained DPA-4 through two sampling methods, which we refer to as thermal-snapshot sampling and
molecular dynamics (MD) sampling. Representative configurations
are then selected for DFT labeling by maximizing information entropy using QUESTS~\cite{schwalbe-kodaModelfreeEstimationCompleteness2025}.
Both sampling methods are examined for AgI, while thermal-snapshot sampling and MD sampling are employed for the vacancy-containing Si supercell and the MoSe$_2$/WS$_2$ heterobilayer, respectively.

\textit{Thermal-snapshot sampling.}---
In the thermal-snapshot method~\cite{srivastavaAcceleratingPredictionPhonon2024}, we generate atomic configurations by sampling the collective atomic displacements associated with harmonic vibrational modes. 
We calculate phonon frequencies and eigenvectors using second-order force constants obtained from pretrained DPA-4.  For a normal mode with frequency $\nu_s$, we sample the mass-weighted
normal coordinate $Q_s$ from the Gaussian distribution of a quantum
harmonic oscillator~\cite{togoImplementationStrategiesPhonopy2023}, 
\begin{equation}
Q_s \sim \mathcal{N}(0,\sigma_s^2),
\qquad
\sigma_s^2 = \frac{h}{8\pi^2\nu_s}
\coth\!\left(\frac{h\nu_s}{2k_{\mathrm B}T_{\mathrm s}}\right),
\label{eq:thermal_snapshot_variance}
\end{equation}
where $T_{\mathrm s}$ is the sampling temperature, $h$ is the Planck
constant, and $k_{\mathrm B}$ is the Boltzmann constant. 
This distribution accounts for both thermal and zero-point atomic motion. The sampled normal coordinates are used to construct atomic displacements and generate pairs of configurations with opposite displacements:
\begin{equation}
\mathbf u_i = \frac{1}{\sqrt{m_i}}\sum_s \mathbf e_{is}Q_s,
\qquad
\mathbf R_i^{(\pm)} = \mathbf R_i^{(0)} \pm \mathbf u_i,
\label{eq:thermal_snapshot_displacements}
\end{equation}
where $m_i$ is the mass of atom $i$, $\mathbf e_{is}$ is the corresponding component of the normalized eigenvector of mode $s$, and $\mathbf R_i^{(0)}$ is the equilibrium position of that atom.

The supercell used for force constant evaluation need not be identical to that used for configuration sampling. When the two supercells differ, we use Fourier interpolation to obtain dynamical matrices at wave vectors commensurate with the sampling supercell and calculate the effective real-space force constants in the sampling supercell by inverse Fourier transformation.

\textit{MD sampling.}---
We run MD simulations in ASE~\cite{hjorthlarsenAtomicSimulationEnvironment2017} with pretrained DPA-4 and extract candidate configurations at regular intervals after equilibration. For AgI, we perform MD simulations in the NPT ensemble at 50~K and zero external pressure to introduce volume variations into the candidate configurations. For the MoSe$_2$/WS$_2$ heterobilayer, we perform simulations in the canonical (NVT) ensemble at 50~K.  A linear restoring force along the layer normal is introduced to maintain a physically reasonable interlayer separation while allowing intralayer vibrations and lateral interlayer motion.

\textit{Configuration selection.}---
For both sampling methods, we use QUESTS to select a predetermined number of representative configurations. Starting with the equilibrium structure, we iteratively add candidate configurations that maximize the information gain relative to the currently selected training set. For MD sampling, the information gain of each configuration is evaluated by summing the contributions from its atomic environments.
For thermal-snapshot sampling, we treat each pair of configurations with opposite displacements as a single candidate. We calculate the information gain for the pair by summing the contributions from both configurations.

\subsection{DFT Labeling and MLFF Fine-Tuning}
\label{sec:methods_labeling_finetuning}

We perform static DFT calculations with VASP~\cite{kresseEfficientIterativeSchemes1996a,kresseEfficiencyAbinitioTotal1996a} using the projector augmented-wave (PAW) method~\cite{blochlProjectorAugmentedwaveMethod1994a,kresseUltrasoftPseudopotentialsProjector1999a}  on the selected configurations to obtain total energies, atomic forces, and virial tensors for fine-tuning. We use the Perdew--Burke--Ernzerhof (PBE) exchange-correlation functional~\cite{perdewGeneralizedGradientApproximation1996a} for the vacancy-containing Si supercell and the MoSe$_2$/WS$_2$ heterobilayer, and its revised form for solids (PBEsol)~\cite{perdewRestoringDensitygradientExpansion2008} for AgI. We include Grimme's second-generation dispersion correction (DFT-D2)~\cite{grimmeSemiempiricalGGAtypeDensity2006} to account for interlayer dispersion interactions in MoSe$_2$/WS$_2$. 
For AgI, vacancy-containing Si, and MoSe$_2$/WS$_2$, we use plane-wave cutoffs (ENCUT) of 520, 520, and 550~eV, respectively. We set electronic convergence thresholds (EDIFF) to $10^{-8}$~eV. 

We use DeePMD-kit~\cite{wangDeePMDkitDeepLearning2018a,zengDeePMDkitV3Multiplebackend2025}
to fine-tune the DPA-4-Neo model~\cite{liDPA4PushingAccuracyCost2026,aisSquareDPA4OMat24} pretrained on the Open Materials 2024 (OMat24) dataset~\cite{barros-luqueOpenMaterials20242026} (referred to as DPA-4 throughout this work). The loss function is a weighted sum of the MAEs in energy, forces, and virials, with respective weights of 20, 20, and 5.
Optimization is performed using the HybridMuon optimizer, with an initial learning-rate warmup followed by cosine decay from $10^{-4}$ to $10^{-6}$.
For a training set containing $N$ configurations, fine-tuning is performed for $30N$ optimization steps. The training duration is specified in optimization steps
rather than epochs because DeePMD-kit automatically adjusts the number of configurations per batch to ensure at least 128 atoms per batch, making the correspondence between optimization steps and epochs dependent on the size of each training structure.

\subsection{Phonon Calculations}
\label{sec:methods_phonon_properties}

Harmonic phonon frequencies and eigenvectors are calculated from second-order force constants using Phonopy~\cite{togoFirstPrinciplesPhonon2015,togoFirstprinciplesPhononCalculations2023}. For AgI at the equilibrium volume, the second- and third-order DFT reference force constants are evaluated using the atomic forces available in the wurtzite AgI dataset in the NIMS Materials Data Repository~\cite{togoDistributionsPhononLifetimes2015}.
The Born effective charges and high-frequency dielectric tensor are taken from the same dataset and used to apply non-analytical corrections (NACs)~\cite{gonzeDynamicalMatricesBorn1997} in both the DFT- and the MLFF-based phonon calculations. We omit NACs for the Si structure with a vacancy because we expect dipolar effects to be weaker than in ionic AgI. We also omit NACs for the MoSe$_2$/WS$_2$ heterobilayer because treating long-range electrostatic interactions in two dimensions is nontrivial~\cite{sohierBreakdownOpticalPhonons2017}. Throughout this work, $\nu_\lambda$ denotes the ordinary frequency of phonon mode $\lambda=(\mathbf{q},s)$, with wave vector $\mathbf{q}$ and branch index $s$.

The volume dependence of phonon frequencies is characterized by the mode Gr\"uneisen parameters, $\gamma_\lambda=-\partial\ln\nu_\lambda/\partial\ln V$, calculated from second- and third-order force constants using Phono3py. Both homogeneous lattice deformation and the associated relaxation of internal atomic coordinates are accounted for. The transferability of the fine-tuned MLFFs across volumes is assessed by calculating phonon dispersions at scaled volumes after relaxing the internal atomic coordinates, without further fine-tuning.

For anharmonic phonon calculations, we use Phono3py~\cite{togoImplementationStrategiesPhonopy2023}
to evaluate phonon self-energies arising from third-order interactions.
The real part of the self-energy ($\Delta_\lambda$) describes the anharmonic frequency shift, while the imaginary part determines the phonon half-linewidth ($\Gamma_\lambda$). The phonon lifetime is given by $\tau_\lambda=(4\pi\Gamma_\lambda)^{-1}$, where $\Gamma_\lambda$ is expressed in ordinary frequency
units and evaluated at the harmonic phonon frequency. Phonon spectral functions are calculated from the frequency dependence of self-energies to resolve anharmonic frequency shifts and peak broadening.

The lattice thermal conductivity is calculated by solving the phonon Boltzmann transport equation (BTE) within the single-mode relaxation-time approximation (RTA):
\begin{equation}
\kappa_{\alpha\beta}(T)
=
\frac{1}{N_q V}
\sum_\lambda
C_\lambda(T)
v_{\lambda,\alpha}v_{\lambda,\beta}
\tau_\lambda(T),
\label{eq:rta_thermal_conductivity}
\end{equation}
where $V$ is the primitive-cell volume, $N_q$ is the number of wave vectors in the full Brillouin-zone mesh, $C_\lambda$ is the mode heat capacity, and
$v_{\lambda,\alpha}$ represents the $\alpha$-component of the phonon group velocity. 
The indices $\alpha$ and $\beta$ denote Cartesian directions. We calculate phonon lifetimes by accounting for three-phonon absorption and decay processes. We evaluate the corresponding scattering integrals using the tetrahedron method~\cite{blochlImprovedTetrahedronMethod1994,togoDistributionsPhononLifetimes2015}. For each material, the crystal structure and volume are kept fixed across all temperatures, thus neglecting thermal expansion and temperature-induced phase transitions, because our objective is to assess the accuracy of MLFF-based calculations against DFT rather than to reproduce experimental measurements.

The vibrational Helmholtz free energy is calculated using Phonopy within the harmonic approximation. At volume $V$ and temperature $T$, the vibrational free
energy per primitive cell is given by
\begin{multline}
F_{\mathrm{vib}}(V,T)
=
\frac{1}{N_q}\sum_\lambda\frac{h\nu_\lambda(V)}{2}
\\
+\frac{k_{\mathrm B}T}{N_q}\sum_\lambda
\ln\!\left[1-e^{-h\nu_\lambda(V)/(k_{\mathrm B}T)}\right],
\label{eq:vibrational_free_energy}
\end{multline}
where $h$ and $k_{\mathrm B}$ are the Planck and Boltzmann constants, respectively. The vibrational free energy per atom is obtained by dividing this quantity by the number of atoms in the primitive cell.

\subsection{PhononAgent Implementation and Execution}
\label{sec:methods_framework}

To build PhononAgent, we extend \href{https://github.com/NousResearch/hermes-agent}{Hermes Agent} with domain-specific skills and the MLFF-phonon toolkit. Using Kimi K3~\cite{kimiTeamK32026} as its underlying LLM, PhononAgent interprets natural-language requests and structural inputs, plans computational workflows, and invokes the appropriate tools through domain-specific skills. We implement five skills covering workflow orchestration, configuration sampling and selection, DFT labeling, MLFF fine-tuning, and phonon calculations. Each skill provides reusable instructions, domain-specific knowledge, and interfaces to the relevant computational tools. For computational tasks that follow well-defined procedures, such as finite-displacement calculations, force constant extraction, and the evaluation of phonon-related properties, we implement these procedures in MLFF-phonon and expose them to the agent through configurable command-line interfaces. This design separates LLM-based decision-making from the implementation of calculations, improving reliability and reproducibility without requiring the LLM to generate computational routines for each task.

PhononAgent is designed with an emphasis on auditability. During execution, PhononAgent monitors task status, examines computational outputs and logs, and modifies scripts or calculation settings in response to execution feedback. If a calculation fails, PhononAgent can retry it automatically with different settings or a different computational strategy. To support reproducibility and traceability, PhononAgent saves intermediate and final outputs throughout the workflow. These include crystal structures, DFT labels, fine-tuned MLFFs, calculation scripts, and execution records. Upon completion, PhononAgent reports the requested results along with the corresponding calculation records. The retained artifacts and records allow interrupted workflows to be resumed and computational results to be independently verified.

%% file: sections/05_data_availability.tex
The source code for MLFF-phonon and PhononAgent can be found at \url{https://github.com/moliyes/MLFF-phonon} and \url{https://github.com/moliyes/phonon-agent}, respectively.

%% file: sections/06_acknowledgments.tex
This work was supported by the National Key R\&D Program of China (Grant No.~\mbox{2022YFA1403000}), the Suzhou Industrial Park Science and Technology Leading Talent Program (Grant No.~\mbox{ZXL2025304}), and the National Natural Science Foundation of China (Grant No.~92477114, 12374096, 12604372, 12504229, and T2600044). It was also sponsored by Fundamental Research Program of Jiangsu (Grant No.~\mbox{BK20250471}) and Suzhou National Laboratory (Project No.~\mbox{SK-1902-2026-005}). We thank DP Technology for providing computational resources.